\documentclass[11pt,a4paper]{article}
\usepackage[margin=23mm]{geometry}
\usepackage{amsmath,amssymb,graphicx,booktabs}
\usepackage[hidelinks]{hyperref}
\graphicspath{{figures/}}
\newcommand{\dd}{\mathrm{d}}
\newcommand{\sech}{\operatorname{sech}}
\newcommand{\HH}{\mathcal H}
\newcommand{\avg}[1]{\langle #1\rangle_+}
\newcommand{\eq}[1]{\eqref{#1}}
\title{Shape Modes of Critical Bubbles near a Spinodal\\[4pt]\large Vanishing First-Order Shift of the Scaled Eigenvalue\\ and First-Order Deformation of the Eigenfunction}
\author{Tomohiro Inagaki and Yuko Murakami\\[4pt]
\small Information Media Center, Hiroshima University, Higashi-Hiroshima 739-8511, Japan\\
}
\date{}
\begin{document}
\maketitle
\begin{abstract}
We study fluctuation modes of critical bubbles near the mean-field spinodal of a first-order phase transition in a scalar field model. As the metastable phase loses stability, its correlation length grows. We use this length to compare the spatial extent of a localized radial mode with the decay length inferred from its eigenvalue. For a quartic perturbation of the cubic potential, the direct change in potential curvature and the deformation of the bubble cancel in the first-order shift of the scaled eigenvalue at a radial dimension $d\simeq3.16352$. The scaled decay length is then stationary to first order in the dimensionless quartic coupling $q$, while the scaled mean-square radius changes linearly. In three dimensions, two critical bubbles at $q=0.05$ and $q\simeq0.18104$ have the same eigenvalue relative to the continuum threshold and the same decay length in units of the bulk correlation length. Their scaled mean-square radii differ by $5.86\%$. Thus the eigenvalue fixes the asymptotic decay of the mode but leaves its spatial distribution undetermined.
\end{abstract}

\section{Introduction}
How much of the spatial structure of a localized fluctuation can we infer from its eigenvalue? Consider a first-order phase transition in which a phase remains locally stable even after another phase becomes energetically favored. A small, nearly uniform displacement of the order parameter still costs free energy. In a mean-field description, the limit at which this local stability is lost is called the spinodal. We approach this limit from the metastable side, where the free-energy cost of long-wavelength fluctuations is small and the bulk correlation length is large.

A critical bubble is a saddle of the free energy that separates shrinking from growing configurations \cite{langer,coleman,linde}. The negative mode describes the instability of the saddle, and the zero modes translate its center. A positive discrete eigenvalue below the continuum describes an internal deformation \cite{varea,iwamatsu}. We focus on the radial shape mode with one node. Its eigenfunction changes sign across the node, so a change in the relative weight of the inner and outer regions can alter the mean-square radius. Far outside the bubble the field is nearly uniform, and the gap between the eigenvalue and the continuum threshold fixes the exponential decay of the amplitude.

As the spinodal is approached, the bubble broadens and the continuum threshold falls. To separate the change of bulk scales from a redistribution of the mode within the bubble, we measure lengths in units of the bulk correlation length and eigenvalues in units of the continuum threshold. Our earlier study of $O(3)$ critical bubbles followed the radial profile, centroid and decay lengths of the shape mode into the thick-wall regime \cite{ptep}. The profile also enters the overlap of a nonlinear source with a scattering state that determines the radiation amplitude \cite{prd}. Here we examine the response of the static fluctuation operator and its localized eigenstate.

Near the spinodal, the shrinking field excursion selects a cubic potential at leading order \cite{unger}. Its validity depends on dimension and on the local mean-field approximation \cite{muratov,wilemski}. Studies of decay rates and fluctuation determinants \cite{matteini,det} motivate isolating the response of a single discrete level. The cubic problem also arises as the ground-state equation of a focusing nonlinear Schr\"odinger model \cite{kwong,weinstein,chang}. The radial spectra in two and three dimensions appear in Figs.~2 and 3 of Ref.~\cite{chang}.

We ask under what conditions a change in the interaction can deform a localized mode without shifting its scaled eigenvalue at first order. A perturbation that preserves rotational symmetry keeps the mode in the radial sector. Within that sector it changes the local curvature directly and also deforms the bubble on which the curvature is evaluated. Rotational symmetry does not require these contributions to cancel. We vary the power of the perturbation and continue the radial equation and its integration measure in dimension to determine when the two contributions balance in the diagonal matrix element. We then examine whether the orthogonal component still changes the eigenfunction. In physical three dimensions we test how much the node and mean-square radius can vary at a fixed eigenvalue ratio over a finite range of couplings.

Section 2 introduces the free-energy model and explains how the loss of stability of the false phase sets the scale for fluctuations. Section 3 identifies the modes that govern bubble growth, translation and changes of shape. Section 4 examines how an interaction alters the local curvature and deforms the bubble, and Section 5 asks when these two effects cancel. Section 6 compares the asymptotic decay length, the radial norm density and its second moment in three dimensions. Section 7 assesses the numerical evidence and the range of validity of the model. Section 8 summarizes the physical implications and open questions.

\section{Model and fluctuation scales}
\subsection{A scalar free-energy model near the spinodal}
We describe a first-order transition in $d$ spatial dimensions by a real scalar order parameter $\varphi(\mathbf r)$ measured from the homogeneous metastable phase (the false phase). We denote by $\mathcal F[\varphi]$ the excess free energy relative to this phase. A gradient costs free energy, whereas a region of the stable phase can lower the bulk free energy. The competition between these contributions gives rise to a critical bubble. With a constant positive gradient coefficient scaled to unity, we expand the local free-energy density about $\varphi=0$ and write
\begin{equation}
 \mathcal F[\varphi]=\int \dd^d r\,\left[\tfrac12|\nabla\varphi|^2+
 \tfrac12 m_{\rm f}^2\varphi^2-\tfrac{g}{3}\varphi^3+
 \sum_{p\ge4}\tfrac{\lambda_p}{p}\varphi^p\right].
\end{equation}
Let $V_{\rm loc}(\varphi)$ be the part of the integrand without gradients. At the metastable minimum, $V_{\rm loc}'(0)=0$ and $V_{\rm loc}''(0)=m_{\rm f}^2>0$. We choose the field orientation so that $g>0$. The couplings $\lambda_p$ describe higher interactions. The mean-field spinodal is the point where this minimum coalesces with the adjacent maximum of the local potential. In our shifted field coordinate the conditions for a generic merger are
\[
 V_{\rm loc}'(0)=V_{\rm loc}''(0)=0,\qquad V_{\rm loc}'''(0)=-2g\ne0 .
\]
We approach this point with $m_{\rm f}^2\to0^+$, keeping $g$ finite and nonzero and the higher couplings regular. Only one field becomes soft. The bulk restoring force weakens and the correlation length $\xi_{\rm f}=1/m_{\rm f}$ diverges. The localized mode is followed on the metastable side and its scaled limit is taken from that side.

Near the merging extrema, the quadratic and cubic terms compete at field amplitudes of order $m_{\rm f}^2/g$. We therefore introduce a dimensionless field $f$ and radial coordinate $y$ by $\varphi=3m_{\rm f}^2 f/g$ and $y=m_{\rm f}r/\sqrt2$, where $r=|\mathbf r|$. Let $U(f)$ denote the local free-energy density in units of $9m_{\rm f}^6/(2g^2)$ and $t_p$ the dimensionless coupling of $f^p$. Then
\begin{equation}
 U(f)=f^2-2f^3+\sum_{p\ge4}t_p f^p,\qquad
 t_p=\frac{2\,3^{p-2}}{p}\frac{\lambda_p(m_{\rm f}^2)^{p-3}}{g^{p-2}} .
 \label{units}
\end{equation}
Each $t_p$ vanishes in the spinodal limit. The resulting cubic potential describes the field range sampled by the saddle even though the stable phase at larger amplitude requires higher interactions. Let $f_b(y)$ denote the spherical saddle centered at the origin, $\Delta\mathcal F$ its free-energy barrier and $\mathcal S_d$ the corresponding dimensionless action. Stationarity and regularity give
\begin{align}
 f_b''+\frac{d-1}{y}f_b'&=U'(f_b),\qquad f_b'(0)=0,\quad f_b(\infty)=0, \label{bounce}\\
 \Delta\mathcal F&=\frac{9m_{\rm f}^4}{g^2}(m_{\rm f}/\sqrt2)^{2-d}\mathcal S_d,\nonumber\\
 \mathcal S_d&=\Omega_{d-1}\int_0^\infty y^{d-1}
 [\tfrac12(f_b')^2+U(f_b)]\,\dd y .\label{barrier}
\end{align}
Primes on $f_b$ and $U$ denote derivatives with respect to $y$ and $f$, respectively. The area of the unit sphere in $d$ dimensions is $\Omega_{d-1}=2\pi^{d/2}/\Gamma(d/2)$. A radius defined at a fixed fraction of the central amplitude scales as $m_{\rm f}^{-1}$ and the barrier as $m_{\rm f}^{6-d}/g^2$.

\subsection{Connection to the thermal quartic family}
To compare the localized mode with the moving bulk threshold, we express both in the dimensionless variables of Refs.~\cite{ptep,prd}. Let $\phi$ denote the thermal scalar field, $v$ its value in the true phase and $\lambda$ the quartic coupling. We use $s=\phi/v$ and $\rho=r/L_0$, where $L_0=2\sqrt2/(v\sqrt\lambda)$. The dimensionless potential $\widehat V$ is defined by $V(\phi)=(\lambda v^4/4)\widehat V(s;\delta)$. The supercooling parameter $\delta$ measures the free-energy difference between the false and true minima, $s=0$ and $s=1$, in these units. To connect to Eq.~\eq{units}, we introduce an intermediate field $\sigma$ and denote the scaled quartic coupling $t_4$ by $q$.
\begin{align}
 \widehat V(s;\delta)&=s^2(1-s)^2-\delta(3s^2-2s^3),\\
 q&=\frac{1-3\delta}{(1-\delta)^2},\qquad
 \sigma=\frac{s}{1-\delta}=qf,\qquad y=\sqrt{2(1-3\delta)}\,\rho . \label{map}
\end{align}
Indeed $\widehat V=(1-\delta)^4(q\sigma^2-2\sigma^3+\sigma^4)$, giving $U=f^2-2f^3+qf^4$. As $\delta$ increases from coexistence at 0 to the spinodal at $1/3$, $q$ decreases from 1 to 0. Let $s_b(\rho)$ be the critical profile in these variables. For the eigenvalue $\Lambda$ of $-\nabla_\rho^2+2\widehat V''(s_b)$ and its scaled counterpart $\mu$, the exact conversion is
\begin{equation}
 \Lambda=2(1-3\delta)\mu,\qquad
 \Lambda_{\rm f}=4(1-3\delta),\qquad
 \frac{\Lambda_{{\rm sh},0}}{\Lambda_{\rm f}}=\frac{\mu_+}{2}.
 \label{ratio}
\end{equation}
Here $\Lambda_{\rm f}=\Lambda_{\rm cont}$ is the continuum threshold set by the false-phase curvature, and $\Lambda_{{\rm sh},0}$ denotes the surviving radial shape branch. Both dimensional curvatures vanish at the spinodal. A nearly constant ratio means that the mode softens at almost the same rate as the bulk. The map \eq{map} is specific to the quartic family. We use $q$ as a curvature parameter in other families without assuming the same map to temperature.

\section{Spectrum of the cubic saddle}
Let $f_0$ solve \eq{bounce} at $t_p=0$. Setting $X=\sqrt2 y$ and $Q(X)=3f_0(y)$ gives $-\Delta_XQ+Q-Q^2=0$. Multiplication by $Q$ and a dilation of $X$ give the Pohozaev identity \cite{pohoz}
\begin{equation}
 (6-d)\int|\nabla_X Q|^2\,\dd^d X=d\int Q^2\,\dd^d X .
\end{equation}
A nontrivial finite-action solution requires $d<6$. We use the positive decaying ground state \cite{kwong}. We label the angular momentum by $\ell$ and the number of radial nodes by $n$. The radial eigenfunction $\psi_{\ell n}$ and eigenvalue $\mu_{\ell n}$ of the Hessian (the second variation of the scaled action) satisfy
\begin{equation}
 \HH_\ell=-\partial_y^2-\frac{d-1}{y}\partial_y+
 \frac{\ell(\ell+d-2)}{y^2}+2-12 f_0(y),\qquad
 \HH_\ell\psi_{\ell n}=\mu_{\ell n}\psi_{\ell n}.
 \label{H}
\end{equation}
Regular solutions behave as $y^\ell$ at the origin. The full operator equals $2L_+$ with $L_+=-\Delta_X+1-2Q$ in the scalar linearization \cite{chang}. Its continuum begins at 2. We use $\psi$ with measure $y^{d-1}\dd y$. In three dimensions the reduced function $u_{\ell n}(\rho)$ of Ref.~\cite{ptep} is proportional to $y\psi$ and vanishes at the origin. For noninteger $d$ we continue only the radial equation and its measure.

\begin{figure}[htbp]\centering
\includegraphics[width=.94\linewidth]{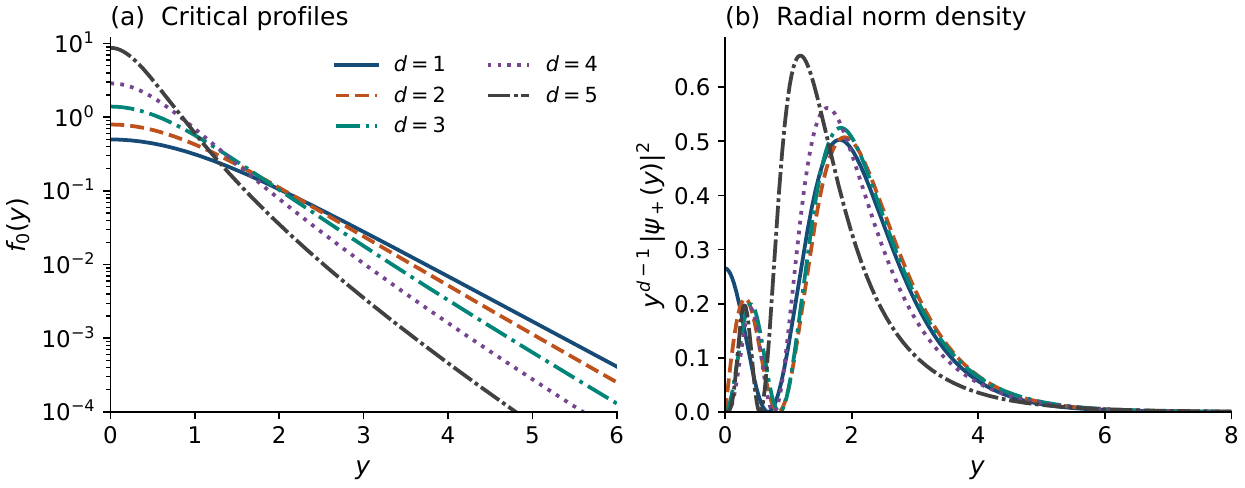}
\caption{Cubic saddle and radial norm density. Each density integrates to one on the half-line. The zero between the lobes marks the node. Panel (a) uses a logarithmic scale.}
\label{modes}\end{figure}

The subscript $-$ labels the unstable radial mode and $+$ the one-node shape mode. The nodeless radial state has $\mu_-<0$. Translating the saddle yields $\HH_1 f_0'=0$. The next radial state $\psi_+$ has one node. Its inner and outer displacements have opposite signs, redistributing the field within the bubble. Its tail scales as $y^{-(d-1)/2}\exp[-\sqrt{2-\mu_+}\,y]$. A smaller gap implies a longer tail in bulk units even as the core narrows (Figure~\ref{modes}).
\begin{table}[htbp]\centering
\caption{Cubic benchmarks including the angular factor in the action. At $d=1$ the action includes both halves of the line and the radial modes are even.}
\label{spec}
\begin{tabular}{crrrrr}\toprule
$d$&$f_0(0)$&$\mathcal S_d$&$\mu_-$&$\mu_+$&$2-\mu_+$\\\midrule
1&0.500000&0.188562&$-2.500000$&1.500000&0.500000\\
2&0.797319&0.861199&$-3.296089$&1.542631&0.457369\\
3&1.397228&3.430272&$-4.728749$&1.598610&0.401390\\
4&2.890645&11.357136&$-7.908743$&1.678814&0.321186\\
5&8.764287&28.246966&$-19.066206$&1.817888&0.182112\\\bottomrule
\end{tabular}\end{table}
For $d=2,3,4,5$ we counted nodes at threshold by setting $\psi=y^\ell v_\ell$ and integrating $v_\ell''+(d+2\ell-1)v_\ell'/y+12f_0 v_\ell=0$ with $v_\ell(0)=1$, $v_\ell'(0)=0$. Up to $y=32$ the counts were $(2,1,0)$ for $\ell=(0,1,2)$ at maximum steps 0.04 and 0.02. This numerical Sturm test supports the radial levels in Table~\ref{spec} and the translation multiplet. The centrifugal barrier increases for $\ell\ge2$. A finite-radius count cannot rigorously exclude a level arbitrarily close to threshold.

\section{Response to an additional interaction}
\begin{figure}[htbp]\centering
\includegraphics[width=.94\linewidth]{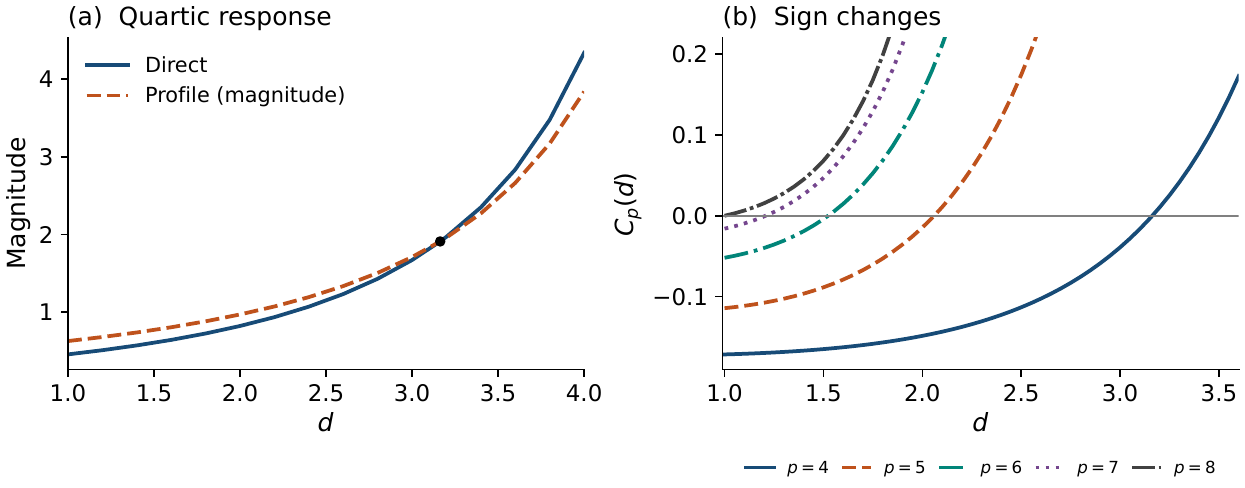}
\caption{(a) Direct curvature term and magnitude of the opposing profile term for $p=4$. (b) Signed first derivatives. The ordinate is restricted to resolve crossings.}
\label{responses}\end{figure}

Consider $U=f^2-2f^3+t f^p$ on the positive branch, with a single dimensionless perturbation strength $t=t_p$. An odd power specifies a local perturbation and may require a stabilizer at large negative field. Write $H=\HH_0$, $\chi=\psi_+$, $m=\mu_+(d,0)$ and use $(a,b)=\int_0^\infty ab\,y^{d-1}\dd y$, $\avg{A}=(\chi,A\chi)/(\chi,\chi)$. Here $m$ denotes a scaled eigenvalue, distinct from $m_{\rm f}$. We denote the first two profile corrections by $h,j$, the first eigenfunction correction by $w$, and the linear and quadratic eigenvalue coefficients by $C_p,D_p$. On the regular decaying branch,
\begin{align}
 f_b&=f_0+th+t^2j+O(t^3),\qquad \psi_+(t)=\chi+tw+O(t^2),\\
 \mu_+(d,t)&=m+tC_p(d)+t^2D_p(d)+O(t^3).\label{exp}
\end{align}
Matching coefficients of \eq{bounce} gives
\begin{equation}
 Hh=-p f_0^{p-1},\qquad Hj=6h^2-Ah,\qquad A=p(p-1)f_0^{p-2}.
\end{equation}
Stationarity removes the first profile variation from the action, giving $\mathcal S_d'(0)=\Omega_{d-1}\int y^{d-1}f_0^p\dd y>0$. The eigenvalue samples the curvature on the displaced profile. With $W=A-12h$ and $Z=p(p-1)(p-2)f_0^{p-3}h-12j$, self-adjointness gives
\begin{align}
 C_p&=\avg{A}-12\avg{h},\qquad (H-m)w=-(W-C_p)\chi,\label{cp}\\
 D_p&=\avg{Z}+\frac{(\chi,(W-C_p)w)}{(\chi,\chi)} .\label{dp}
\end{align}
We fix $\chi(0)=1$ and $w(0)=0$ for the response equations. The subtraction of $C_p$ in \eq{dp} ensures invariance under $w\mapsto w+\alpha \chi$. A cancellation dimension $d_*(p)$ satisfies $C_p(d_*)=0$. The eigenvalue itself stays positive. At $d=3$ the quartic interaction contributes $+1.670965$ directly to $C_4$. The change in the bubble profile contributes $-1.710157$, leaving a net response of $-0.039192$ (Figure~\ref{responses}).

\section{An exact endpoint and its continuation}
\subsection{An inverse independent of the perturbing power}
At $d=1$ put $x=y/\sqrt2$, $z=\sech^2x$. In the even sector the P\"oschl--Teller operator and its positive bound state are
\begin{equation}
 f_0=z/2,\quad H=-\tfrac12\partial_x^2+2-6z,\quad
 \chi=\sqrt z(5z-4),\quad m=3/2 .
\end{equation}
The odd translation state is excluded by the Neumann condition. A single inverse suffices for all powers because $(\chi^2,h)=-p(H^{-1}\chi^2,f_0^{p-1})$. Direct substitution gives
\begin{align}
 \eta=H^{-1}\chi^2&=-4x\partial_x z-\tfrac{43}{6}z+\tfrac{25}{4}z^2,\\
 H z^a&=(2-2a^2)z^a+[a(2a+1)-6]z^{a+1}.\label{poly}
\end{align}
Using $N=\int_0^\infty \chi^2\dd x=8/3$ and $I_a=\int_0^\infty z^a\dd x=\tfrac12{\rm B}(a,1/2)$, we obtain
\begin{align}
 C_p(1)&=\frac{p}{N}\int_0^\infty[(p-1)\chi^2 f_0^{p-2}+12\eta f_0^{p-1}]\,\dd x\\
 &=\frac{3}{2^p}\frac{(p-8)(p-3)(p-1)}{2p-1}I_{p-1}.\label{exact}
\end{align}
The reduction uses $I_{a+1}/I_a=2a/(2a+1)$ and $\int x(\partial_x z)z^{p-1}\dd x=-I_p/p$. For $p>3$ the sign is exactly that of $p-8$. The separate zero at $p=3$ follows by rescaling the cubic coefficient, which leaves the Hessian on the rescaled saddle unchanged in every dimension.

At $p=8$, Eq.~\eq{poly} closes the equations for $h,j$ on polynomials of degrees 6 and 11 in $z$ without constant terms. The equation for $w/\sqrt z$ closes at degree 7 with $w(0)=0$. Matching powers and integrating with $I_a$ gives
\begin{equation}
 D_8(1)=\frac{2112}{676039}=0.00312408012\ldots .
\end{equation}
Thus the loss of the linear term leaves a nonzero quadratic shift. This example checks the numerical discretization independently.

\subsection{Local existence and numerical continuation}
Let $A_*=\partial_p C_p(1)|_{p=8}=21I_7/256$ by \eq{exact}. Appendix~\ref{der} evaluates the independent derivative $B_*=\partial_d C_8(1)$ and gives $0.054060<B_*<0.054061$. Both are positive. The implicit function theorem on the regular branch gives
\begin{equation}
 d_*(p)=1+\frac{A_*}{B_*}(8-p)+O((8-p)^2),\qquad
 \frac{A_*}{B_*}\simeq0.17247409 .\label{tangent}
\end{equation}
In a neighborhood of $(8,1)$ there is one interior root for $p<8$ and none with $d\ge1$ for $p>8$. To justify local continuation one may extend $f^p$ as $|f|^p$ near $p=8$. On Neumann functions the apparent singularity of $\psi'/y$ is removable by averaging $\psi''$ from 0 to $y$. Thus the radial drift is a bounded perturbation from twice differentiable to continuous functions with a small exponential weight. At the endpoint the even saddle linearization is invertible. The simple eigenvalue together with the central normalization gives an invertible bordered eigenproblem. The weight can be taken smaller than both decay exponents. These facts allow local differentiation in $p$ and $d$.
\begin{figure}[htbp]\centering
\includegraphics[width=.92\linewidth]{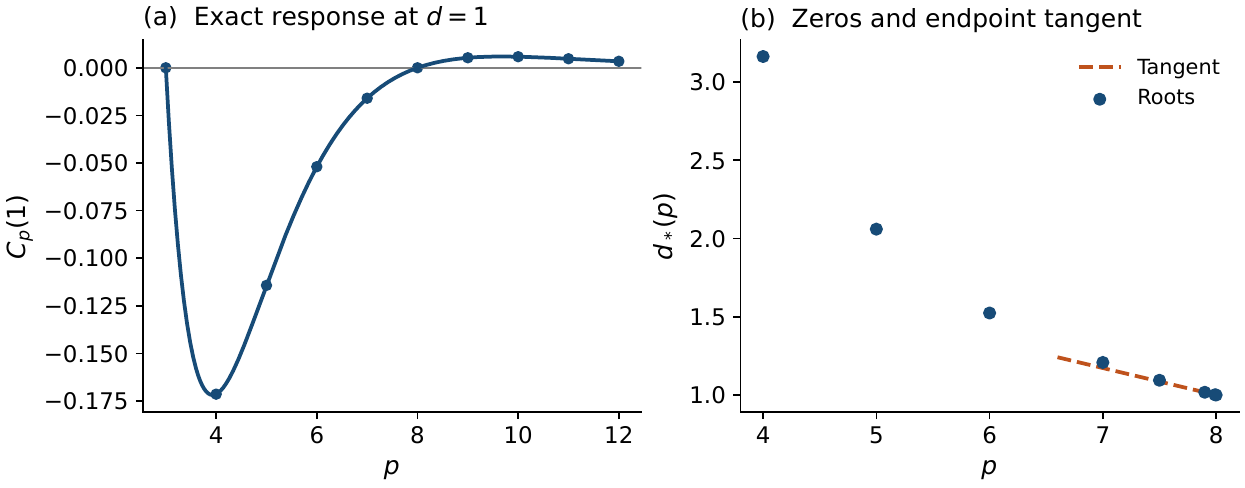}
\caption{Exact sign rule and continuation of the cancellation dimension. The dashed line is the local prediction \eq{tangent}. The noninteger powers 7.5, 7.9 and 7.99 give $d_*=1.094313$, 1.017548 and 1.001728.}
\label{endpoint}\end{figure}

Away from the endpoint a sufficient condition for $3<p<8$ is a positive value of $C_p$ at some higher dimension on the same continuous isolated branch. For $p=4,5,6,7$ we find respectively $0.121128$, $0.655325$, $2.138583$ and $0.004607$ at $d=3.5,3,3,1.25$. Together with the exact negative endpoint values these samples bracket the roots in Figure~\ref{endpoint} and Table~\ref{roots}. For integers $9\le p\le20$ the sampled responses were positive throughout $1\le d\le5$ at step 0.05.
\begin{table}[htbp]\centering
\caption{Response zeros. Columns 3 and 4 compare collocation and extrapolated finite volumes. The last column is evaluated at the root by \eq{dp}.}
\label{roots}
\begin{tabular}{ccrrrr}\toprule
$p$&$C_p(1)$&$d_*^{\rm col}$&$d_*^{\rm FV}$&$m(d_*)$&$D_p(d_*)$\\\midrule
4&$-6/35$&3.163520976&3.163520973&1.609618&0.178190\\
5&$-4/35$&2.060098164&2.060098164&1.545551&0.130607\\
6&$-4/77$&1.524146760&1.524146761&1.521051&0.049461\\
7&$-16/1001$&1.208093671&1.208093673&1.508053&0.013652\\
8&0&1&---&1.500000&0.003124\\\bottomrule
\end{tabular}\end{table}

\section{Finite curvature in three dimensions}
\subsection{Interaction dependence of the eigenvalue}
We now ask how the response appears in a three-dimensional thermal bubble. To separate the effects of the quartic, quintic and sextic interactions, we use a common curvature variable $q$ and dimensionless coefficients $a,b,c$, respectively. At fixed $d$, the potential and the shift from the spinodal eigenvalue are
\begin{align}
 U&=f^2-2f^3+aq f^4+bq^2 f^5+cq^3 f^6,\label{family}\\
 \Delta\mu_+&\equiv\mu_+(q)-m=a C_4 q+(a^2D_4+bC_5)q^2+O(q^3).\label{mix}
\end{align}
The ordering follows from \eq{units} for fixed interactions. At $d_*(4)$, $a=c=1$, the quadratic coefficient is $0.178189614+0.945633104b$. Tuning $b=-0.1884341963$ removes it to the stated precision. For $q=0.008,0.004,0.002,0.001$ direct values of $\Delta\mu_+/q^3$ are $3.1771,3.1586,3.1494,3.1451$. This additional cancellation requires a choice of interactions. It illustrates why the first-order zero of the quartic response does not fix the next coefficient.

In three dimensions $m=1.5986102314$. For $a=1$ the first two coefficients are $-0.039191933$ and $0.120187541+0.655325319b$. The tangent at the origin is common to A, B and C in Table~\ref{finite}. Their subsequent separation tests how much the first-order cancellation explains. For D the leading interaction is sextic and the natural variable is $q^3$. Its first two terms are $2.138582679q^3-1.917673796q^6$.
\begin{table}[htbp]\centering
\caption{The scaled eigenvalue reaches its minimum at $q_{\min}$ and returns to $m$ at $q_{\rm ret}>0$. For A the search for the return was extended from 0.2 to 0.24.}
\label{finite}
\begin{tabular}{ccrrrr}\toprule
&$(a,b,c)$&$q_{\min}$&$\mu_{+,\min}$&$q_{\rm ret}$&$\Delta\mu_+(0.2)$\\\midrule
A&$(1,0,0)$&0.119037&1.596047&0.218606&$-0.000923$\\
B&$(1,0.35,1)$&0.037702&1.597788&0.069355&$+0.037024$\\
C&$(1,-0.35,1)$&0.091586&1.595822&0.150009&$+0.009253$\\
D&$(0,0,1)$&0&1.598610&---&$+0.016982$\\\bottomrule
\end{tabular}\end{table}
\begin{figure}[htbp]\centering
\includegraphics[width=.96\linewidth]{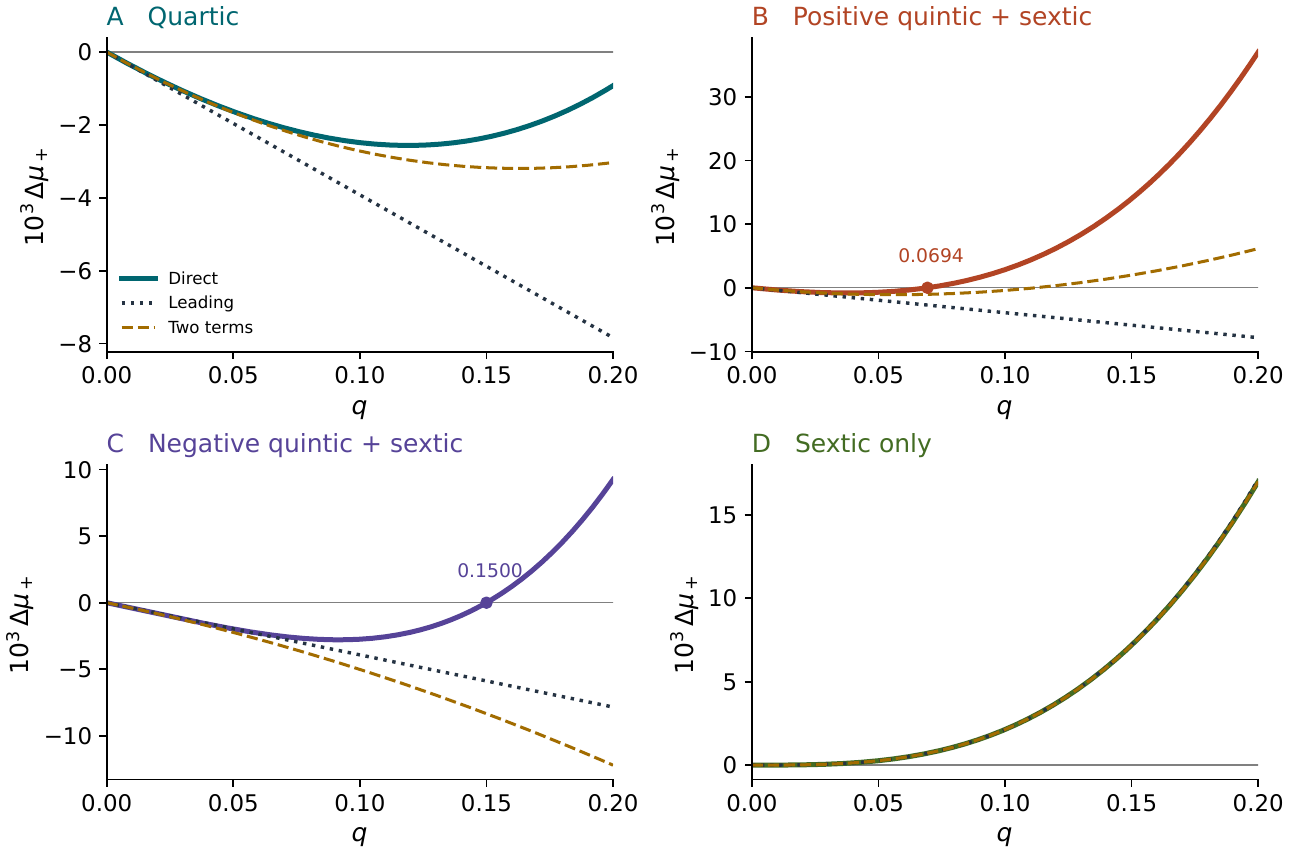}
\caption{Scaled shift in three dimensions. Solid curves give direct solutions. Dotted and dashed curves retain one and two terms, respectively. Dots in B and C mark nonzero returns. Panel D uses powers of $q^3$. Vertical scales differ.}
\label{curves}\end{figure}

For A, $0\le q\le0.2$ corresponds to $0.300735\lesssim\delta\le1/3$ including the limiting endpoint. The minimum occurs at $\delta\simeq0.314699$. In A the largest drop in Figure~\ref{curves} is $0.1603\%$ of $m$. Over the same range $\mu_-$ changes from $-4.728749$ to $-3.600433$. The saddle is therefore changing appreciably even while the mode-to-threshold ratio is nearly stationary. The small slope is explained by \eq{cp}. The small variation across the whole interval is a separate numerical finding. At the nonzero returns $\Delta\mu_+=0$ the slopes are approximately $0.0560,0.0559,0.1088$ for A, B and C.

A control with $(a,b,c)=(1,0,1)$ agrees with A through second order. At $q=0.1$ it gives $\Delta\mu_+=+0.00004136$ compared with $-0.00248626$ in A. The sextic term alone can thus change the sign. In C at $q=0.05$ the direct shift is $-0.00197244$, compared with $-0.00195960$ and $-0.00223254$ at first and second order. The cubic coefficients estimated by symmetric differences of $\partial_q\mu_+$ and extrapolation at steps 0.004 and 0.002 are 0.20443, 2.77510 and 1.91093 for A, B and C. Negative steps here refer only to local continuation. In C the omitted positive cubic term partly cancels the negative quadratic term.

\subsection{Spatial extent of the radial mode}
Does the weak response of the eigenvalue imply a similarly weak deformation of the mode? We compare the decay length of the amplitude in the asymptotic region with the second moment of its full radial distribution. Write $P_+(y)$ for the radial norm density, $M_2$ for the mean-square radius in scaled coordinates, and $\xi_{\rm loc}$ for the amplitude decay length. With $\xi_{\rm f}=1/m_{\rm f}$,
\begin{equation}
 P_+(y)=\frac{y^{d-1}|\psi_+(y)|^2}{(\psi_+,\psi_+)},\quad
 M_2=\int_0^\infty y^2P_+(y)\,\dd y=\frac{\langle r^2\rangle_+}{2\xi_{\rm f}^2},\quad
 \frac{\xi_{\rm loc}}{\xi_{\rm f}}=\frac{1}{\sqrt{1-\mu_+/2}} .
\end{equation}
The last identity follows from the far-field exponential. Consequently, $C_4=0$ forces the first derivative of the scaled decay length to vanish. The second moment also probes the interior. Differentiating the normalized mode at $q=0$ gives
\begin{equation}
 \left.\partial_q M_2\right|_0
 =\frac{2(\chi,y^2 w_\perp)}{(\chi,\chi)},\qquad
 w_\perp=w-\chi\frac{(\chi,w)}{(\chi,\chi)} .
\end{equation}
At $d_*(4)$ the expectation of $W$ vanishes, but $W\chi$ still drives the orthogonal response in Eq.~\eq{cp}. We obtain $\|w_\perp\|/\|\chi\|=0.67540$ and $\partial_q\ln M_2|_0=0.40794$. The latter is 0.30691 at $d=3$. The first-order cancellation therefore leaves a measurable redistribution of the normalized mode.
\begin{figure}[!htb]\centering
\includegraphics[width=1\linewidth]{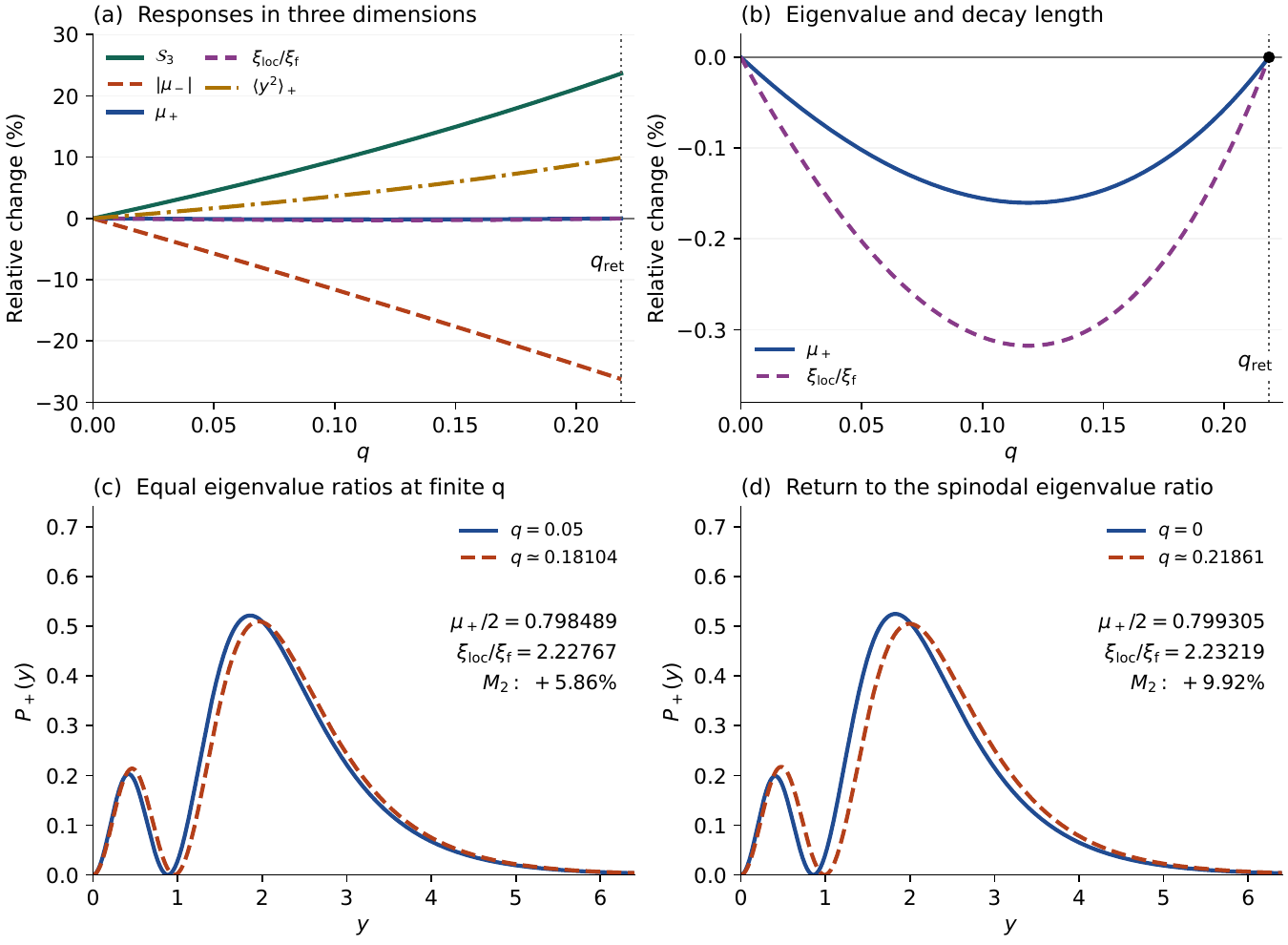}
\caption{Quartic model A in three dimensions. (a) Relative changes $100[X(q)/X(0)-1]$ up to the return point $q_{\rm ret}$ (vertical dotted line). (b) Enlarged view of the scaled eigenvalue and relative decay length. Both changes vanish at the black dot. (c,d) Normalized radial densities at equal eigenvalue ratios for two finite couplings (c) and for the spinodal limit and the return point (d). In each pair the dashed curve has the larger mean-square radius.}
\label{spatial}\end{figure}

Figure~\ref{spatial}a compares the responses of the bubble and its radial modes up to $q_{\rm ret}\simeq0.21860623$. We use the scaled barrier $\mathcal S_3$ because the dimensional barrier vanishes at the spinodal. By the return point, $\mathcal S_3$ has increased by $23.64\%$ and $|\mu_-|$ has decreased by $26.22\%$. On the enlarged scale in Figure~\ref{spatial}b, the positive eigenvalue and the relative decay length first decrease and then recover their limiting values. This gives two ways to compare spatial profiles with the same asymptotic decay in bulk units.

Figure~\ref{spatial}c compares two bubbles at finite curvature. Since $\mu_+(q)$ has a minimum, we fixed $q_1=0.05$ and solved $\mu_+(q_2)=\mu_+(q_1)$ on the increasing branch. At $q_2\simeq0.18103751$, both profiles give $\mu_+=1.59697824$ and $\xi_{\rm loc}/\xi_{\rm f}=2.22766946$. The node moves from $y=0.88296$ to $0.96271$, and $M_2$ rises from $5.97269$ to $6.32284$, a $5.86\%$ increase relative to the first bubble. Repeating the matching at outer radii 32 and 42 changes $q_2$ by less than $10^{-9}$.

Figure~\ref{spatial}d compares the two endpoints of the curves in panel (b). At $q_{\rm ret}$ the node has moved from $y=0.85870$ to $0.99129$, and the outer peak has shifted outward. Since $M_2$ weights the radial density by $y^2$, this redistribution raises $M_2$ from $5.87486$ to $6.45740$ ($9.92\%$), even though the exponential decay length has returned to its initial value in bulk units. The slope $\partial_q\mu_+\simeq0.0560$ at the return point is nonzero. The equality in panel (b) compares two distinct couplings and does not require a stationary eigenvalue at either endpoint.

\section{Numerical controls and scope}
We solved the regular radial boundary problems by adaptive collocation with vanishing outer values. The norm convention in Figure~\ref{modes} is imposed after solving. For the roots, pairs of outer radius and residual tolerance were $(28,2\times10^{-6})$, $(38,10^{-7})$ and $(32,2\times10^{-9})$. Brent refinement gave a spread below $10^{-7}$. A second calculation used cell-centered finite volumes, shell weights $(y_{i+1}^d-y_i^d)/d$ and zero central flux. We diagonalized the symmetric matrix after weighting by the square roots of the shell volumes. The one-node state was selected by eigenvalue order.

The finite-volume check evaluated \eq{dp} with a projected inverse on the complement of $\chi$, averaging shifts $\pm10^{-5}$. We used the radial interval $0\le y\le32$ for mesh spacings $\Delta y=0.02,0.01,0.005$ and $0\le y\le40$ for $\Delta y=0.0025$. We extrapolated the two finest meshes to zero spacing assuming a leading error proportional to $(\Delta y)^2$. The differences in $D_p$ for $p=4$ through 7 were below $3\times10^{-9}$. As a direct check at the quartic zero, $[\mu_+(t)-m-tC_4]/t^2$ gave 0.178450 and 0.178321 at $t=0.001$ and 0.0005, extrapolating linearly to 0.178192.

In three dimensions we used centered differences for $yf_b$ and $y\psi$ on $[0,32]$ at spacings 0.02, 0.01 and 0.005, eliminating the first two even error terms. In the four-model scan up to $q=0.2$, all 804 samples ($\Delta q=0.001$) gave $\mu_-<0<\mu_+<2$. Agreement with independent collocation at 44 points was within $1.2\times10^{-11}$ in $\mu_+$. Solving simultaneously for derivatives with respect to $q$ locates the minima without differencing nearby levels. Varying the outer radius from 32 to 42 changed the reported locations by less than $5\times10^{-11}$.

At $q=0,0.05,0.10,0.15,0.20$ in A, the scaled barrier and $M_2$ from finite differences agree with collocation at radius 42 to within $5\times10^{-10}$ in absolute value. The barrier was evaluated both from the full action and from its stationary form $4\pi\int y^2(f_b^3-qf_b^4)\,\dd y$.

For Figure~\ref{spatial}a,b we extended the quartic grid from $q=0.200$ to $0.218$ in steps of $0.001$ and added the matched endpoint $q_{\rm ret}$. At that endpoint the extrapolated values of $\mathcal S_3$, $|\mu_-|$, $\mu_+$, $\xi_{\rm loc}/\xi_{\rm f}$ and $M_2$ each agree with collocation at radius 42 to within $5\times10^{-10}$ in absolute value.

For Figure~\ref{spatial}c,d we repeated both matches at outer radius 32 with residual tolerance $2\times10^{-8}$ and at radius 42 with tolerance $2\times10^{-9}$. The changes in $q_2$ and $q_{\rm ret}$ were below $10^{-10}$. All four values of $M_2$ changed by less than $7\times10^{-10}$, including $M_2(q_{\rm ret})=6.45740$.

The original solvers and reference data through $q=0.2$, together with the matched profiles, are archived on Zenodo \cite{code}. The extension above uses the same solver and mesh spacings.

The analysis assumes a canonical local gradient energy. A field-dependent stiffness, another soft field or a nonlocal kernel can modify the leading response. At fixed temperature the static Hessian measures free-energy cost. A dynamical frequency additionally requires a kinetic term and a treatment of damping. The mean-field saddle may itself become unreliable when the barrier becomes comparable to thermal fluctuations \cite{wilemski}.

\section{Conclusions}
For a localized radial fluctuation of a critical bubble near the spinodal, the eigenvalue relative to the continuum threshold fixes the exponential decay length far outside the bubble in units of the bulk correlation length. It does not determine where the eigenfunction changes sign or how the norm is distributed between the inner and outer regions. Even the mean-square radius cannot be inferred from this eigenvalue ratio alone.

We traced this difference to two effects of a perturbation of the scalar potential. It changes the local curvature directly and deforms the critical bubble. The two contributions can cancel in the projection of the perturbed fluctuation operator along the original mode, while the orthogonal component still deforms its normalized eigenfunction at first order.

In one dimension the linear eigenvalue shift vanishes exactly for a perturbation of power $p=8$. The cancellation moves to higher radial dimension as $p$ decreases near 8. For the quartic interaction ($p=4$), we find $C_4(d_*)=0$ at $d_*\simeq3.16352$. At this dimension the scaled eigenvalue and the decay length in bulk correlation units first change at second order. The proximity of this zero to three dimensions helps explain why only $2.35\%$ of the direct curvature contribution survives in magnitude at $d=3$.

In the three-dimensional quartic model, the scaled barrier $\mathcal S_3$ increases by $21.13\%$ between the spinodal limit and $q=0.2$. The dimensional free-energy barrier that enters the thermal nucleation exponent is $\Delta\mathcal F=9\sqrt{2}\,m_{\rm f}^3\mathcal S_3/g^2$ by Eq.~\eq{barrier} and vanishes in the spinodal limit. Over this interval the scaled eigenvalue varies by less than $0.17\%$. At $q=0.2$ the relative decay length falls by $0.115\%$, while the scaled mean-square radius increases by $8.74\%$. At $q_{\rm ret}$ the scaled eigenvalue has recovered its spinodal value, while the mean-square radius in scaled coordinates has increased by $9.92\%$. The distinction is particularly clear for the bubbles at $q=0.05$ and $q\simeq0.18104$. They have equal scaled eigenvalues and relative decay lengths, yet their nodes lie at different radii and their scaled mean-square radii differ by $5.86\%$.

For a scalar field with a canonical kinetic term, the linear mode frequency satisfies $\omega_+^2/m_{\rm f}^2=\mu_+/2$. In the small-amplitude limit the $n$th harmonic can propagate in the false phase when $n^2\mu_+/2>1$ \cite{prd}. The weak response of $\mu_+$ thus keeps the mode below the continuum and its second harmonic above threshold throughout the quartic scan. The radiation amplitude also depends on the overlap of the nonlinear source with a continuum state. Comparing these overlaps for the two matched bubbles would test how the spatial redistribution affects radiation at a fixed frequency ratio. Further questions concern the uniqueness of the cancellation curve and the response to a field-dependent gradient coefficient.

\section*{Acknowledgments}
The authors used ChatGPT (GPT-6.3 Astra, OpenAI) to assist with coding and manuscript preparation. The authors verified the results and take full responsibility for the manuscript.

\clearpage
\appendix
\section{Transverse derivative at the endpoint}\label{der}
Here primes on profiles denote $y$ derivatives. At $d=1$ and fixed $p=8$ write $F=f_b(t)$, $\chi_t=\psi_+(t)$ and $H_t=-\partial_y^2+U''(F)$. Differentiation of the saddle equation gives $H_t\partial_d F=F'/y$. Differentiate the eigenproblem before taking the inner product. With $K=H_t^{-1}[U'''(F)\chi_t^2]$, even boundary conditions and integrals over the positive half-line,
\begin{equation}
 \partial_d\mu_+=\frac{\int(-\chi_t\chi_t'+KF')\,\dd y/y}{\int \chi_t^2\,\dd y}.
\end{equation}
With a dot for $\partial_t|_0$, the inverse satisfies
\begin{align}
 K_0&=-12\eta=96yf_0'+P,\qquad P=86z-75z^2,\\
 H\dot K&=336f_0^5\chi^2-24\chi w-WK_0,\qquad
 \dot K=96yh'-9yf_0'+R,\\
 HR&=336 f_0^5 \chi^2-24\chi w-WP+192h''-18f_0'' .
\end{align}
The last equation follows from $[H,y\partial_y]$ or by direct differentiation. It determines a polynomial $R$ in $z$ by \eq{poly}. With $M=\partial_d m|_1$, differentiation of the quotient gives
\begin{align}
 B_*\int \chi^2\dd y={}&\int[-(\chi w)'+R f_0'+P h']\frac{\dd y}{y}\nonumber\\
 &+\int(192f_0'h'-9f_0'^2-2M\chi w)\,\dd y .
\end{align}
To evaluate the first integral, change to $x=y/\sqrt2$. For integer $n\ge1$, cosine inversion with an Abel regulator and the beta integral for the transform of $\sech^{2n}x$ give
\begin{equation}
 \int_0^\infty\frac{\partial_x z^n}{x}\dd x=
 -\frac12\int_0^\infty\frac{\pi k^2}{\sinh(\pi k/2)}
 \prod_{l=1}^{n-1}\frac{k^2+4l^2}{2l(2l+1)}\,\dd k .
\end{equation}
Expansion in odd exponentials reduces the result to rational coefficients and odd zeta values through $\zeta(17)$. The archived file \texttt{computation/slope.txt} gives the polynomial and exact sum \cite{code}. Bounding each series tail after 100 terms between the integrals beginning at 101 and 100, and using alternating arctangent bounds for $\pi$, gives $0.05406029<B_*<0.05406040$. Numerically $M\simeq0.03780510$ and $B_*\simeq0.0540603473$.

\end{document}